\documentclass[aps,prl,reprint,superscriptaddress]{revtex4-2}
\usepackage[T1]{fontenc}
\usepackage{times}
\usepackage{float}
\usepackage{graphicx,color}
\usepackage{amsfonts,amsmath,amssymb,amsbsy}
\usepackage[colorlinks=true, linkcolor=blue, citecolor=blue, urlcolor=blue]{hyperref}
\def\D{\Gamma}

\let\mathbf=\boldsymbol

\def\blue#1{\textcolor{blue}{#1}}

\def\JMMM#1{\textcolor[rgb]{1.00,0.41,0.13}{#1}}
\def\JMMM#1{\textcolor[rgb]{0.00,0.00,0.00}{#1}}
\def\emph#1{\textcolor{black}{#1}}
\def\emph#1{\textcolor{magenta}{#1}}
\begin{document}

\title{Self-Organization in Binary Mixtures of Ferromagnetic and Antiferromagnetic Skyrmions}

\author{Xichao Zhang}
\thanks{These authors contributed equally to this work.}
\affiliation{Department of Electronic and Computer Engineering, The Hong Kong University of Science and Technology, Clear Water Bay, Kowloon, Hong Kong, China}
\affiliation{Department of Physics, The Hong Kong University of Science and Technology, Clear Water Bay, Kowloon, Hong Kong, China}
\affiliation{IAS Center for Quantum Matter, The Hong Kong University of Science and Technology, Clear Water Bay, Kowloon, Hong Kong, China}

\author{Zhenyu Zhang}
\thanks{These authors contributed equally to this work.}
\affiliation{Department of Physics, The Hong Kong University of Science and Technology, Clear Water Bay, Kowloon, Hong Kong, China}

\author{Charles Reichhardt}
\affiliation{Theoretical Division and Center for Nonlinear Studies, Los Alamos National Laboratory, Los Alamos, New Mexico 87545, USA}

\author{Cynthia J. O. Reichhardt}
\affiliation{Theoretical Division and Center for Nonlinear Studies, Los Alamos National Laboratory, Los Alamos, New Mexico 87545, USA}

\author{\\ Masahito Mochizuki}
\affiliation{Department of Applied Physics, Waseda University, Okubo, Shinjuku-ku, Tokyo 169-8555, Japan}

\author{Qiming Shao}
\email[Email:~]{eeqshao@ust.hk}
\affiliation{Department of Electronic and Computer Engineering, The Hong Kong University of Science and Technology, Clear Water Bay, Kowloon, Hong Kong, China}
\affiliation{Department of Physics, The Hong Kong University of Science and Technology, Clear Water Bay, Kowloon, Hong Kong, China}
\affiliation{IAS Center for Quantum Matter, The Hong Kong University of Science and Technology, Clear Water Bay, Kowloon, Hong Kong, China}
\affiliation{State Key Laboratory for Displays and Opto-Electronics, The Hong Kong University of Science and Technology, Clear Water Bay, Kowloon, Hong Kong, China}

\author{Rui Zhang}
\email[Email:~]{ruizhang@ust.hk}
\affiliation{Department of Physics, The Hong Kong University of Science and Technology, Clear Water Bay, Kowloon, Hong Kong, China}
\affiliation{State Key Laboratory for Displays and Opto-Electronics, The Hong Kong University of Science and Technology, Clear Water Bay, Kowloon, Hong Kong, China}
\affiliation{Center for AI for Scientific Discoveries, The Hong Kong University of Science and Technology, Clear Water Bay, Kowloon, Hong Kong, China}

\begin{abstract}
We predict an emergent behavior in binary mixtures of ferromagnetic (FM) and antiferromagnetic (AFM) skyrmions. By exploiting alternating interlayer exchange couplings, we consider a trilayer system consisting of two bilayer skyrmion species: FM skyrmions with topological charge $Q=1$ and AFM skyrmions with $Q=0$. The two species interact repulsively and exhibit distinct damping-dependent diffusivities and topology-dependent gyrotropic responses. When initially mixed, AFM skyrmions undergo rapid translational diffusion and can separate from the FM species, which become caged; the less diffusive FM skyrmions show odd diffusive dynamics with collective rotations. The two species can remix as the spacing between the slowly diffusing FM skyrmions increases. Extremely high initial densities may lead to a jammed state, where skyrmion motion and segregation are suppressed. The resulting nonequilibrium segregation is long lived on the observation time scale and suggests opportunities for devices based on transient demixing of quasiparticle mixtures.
\end{abstract}

\date{December 18, 2026}


\maketitle

\begin{figure}[t]
\centerline{\includegraphics[width=0.475\textwidth]{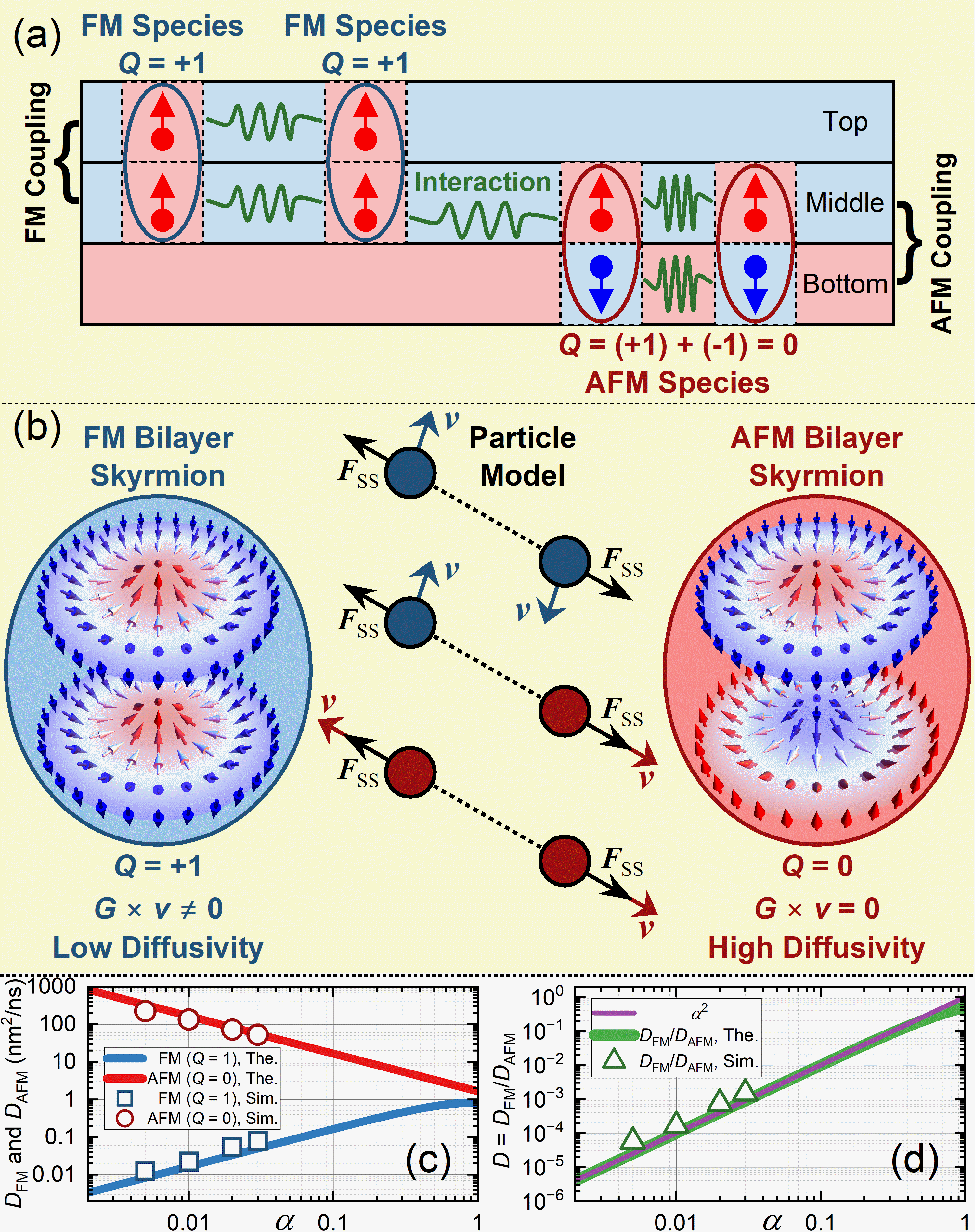}}
\caption{%
A binary mixture of FM and AFM skyrmions.
(a) A magnetic trilayer can host both FM bilayer skyrmions with $Q=1$ and AFM bilayer skyrmions with $Q=0$. The top and middle layers are weakly coupled via FM interlayer exchange interaction, whereas the middle and bottom layers are weakly coupled via AFM interlayer exchange interaction. In this system, skyrmions interact with each other through repulsive interactions.
(b) Schematic showing the distinct spin configurations of FM and AFM bilayer skyrmions in the spin-based model. Their mutual interactions in the particle-based model are indicated, with the blue and red particles representing the slow FM and fast AFM species, respectively.
(c) $\alpha$-$D_{\text{FM}}$ and $\alpha$-$D_{\text{AFM}}$ relations obtained at $T=10$ K. Theoretical solutions are obtained with $\D\approx G$.
(d) Theoretical [Eq.~(\ref{eq:Diffusion_Ratio_Alpha})] and simulated $\alpha$-$D$ relations.
}
\label{FIG1}
\end{figure}

\begin{figure*}[t]
\centerline{\includegraphics[width=0.99\textwidth]{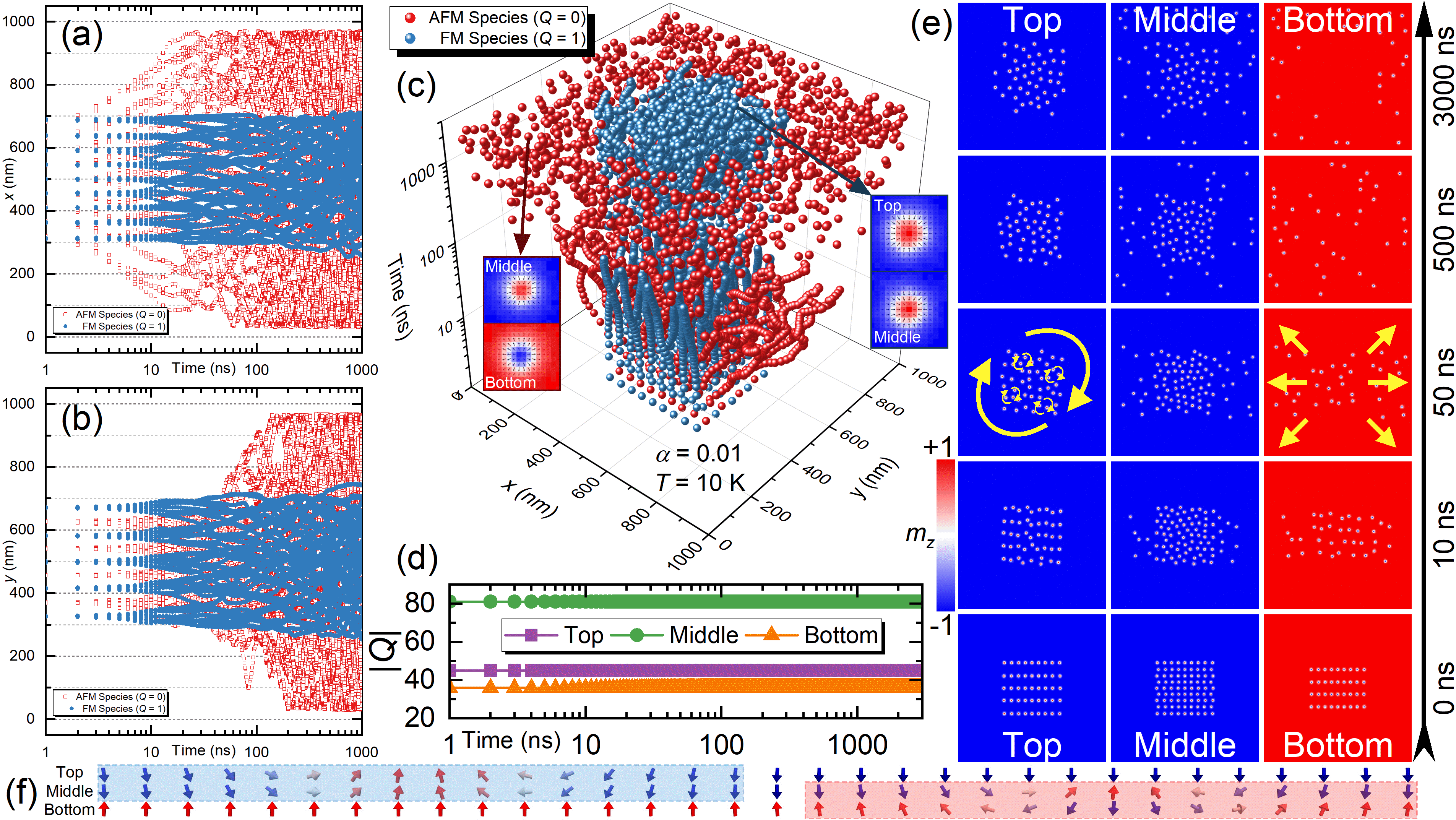}}
\caption{%
Spin dynamics of demixing and caging in a binary mixture of FM and AFM skyrmions ($\alpha=0.01$).
Time-dependent (a) $x$ and (b) $y$ positions of the FM and AFM skyrmions.
(c) Time-dependent positions of all skyrmions in the $x$-$y$ plane. Some data points are omitted for clarity. Insets show top-view spin configurations of selected FM and AFM skyrmions at $t=3000$ ns.
(d) Time-dependent total number of skyrmions $|Q|$ in each magnetic layer. No skyrmion is annihilated.
(e) Top $x$-$y$ views of the spin configurations of the top, middle, and bottom layers at selected times. Yellow arrows indicate general motion directions.
(f) Cross-sectional $y$-$z$ view of a selected region of the magnetic trilayer at $t=0$ ns, highlighting the relaxed spin configurations of an FM skyrmion and an AFM skyrmion.
}
\label{FIG2}
\end{figure*}

\begin{figure}[t]
\centerline{\includegraphics[width=0.475\textwidth]{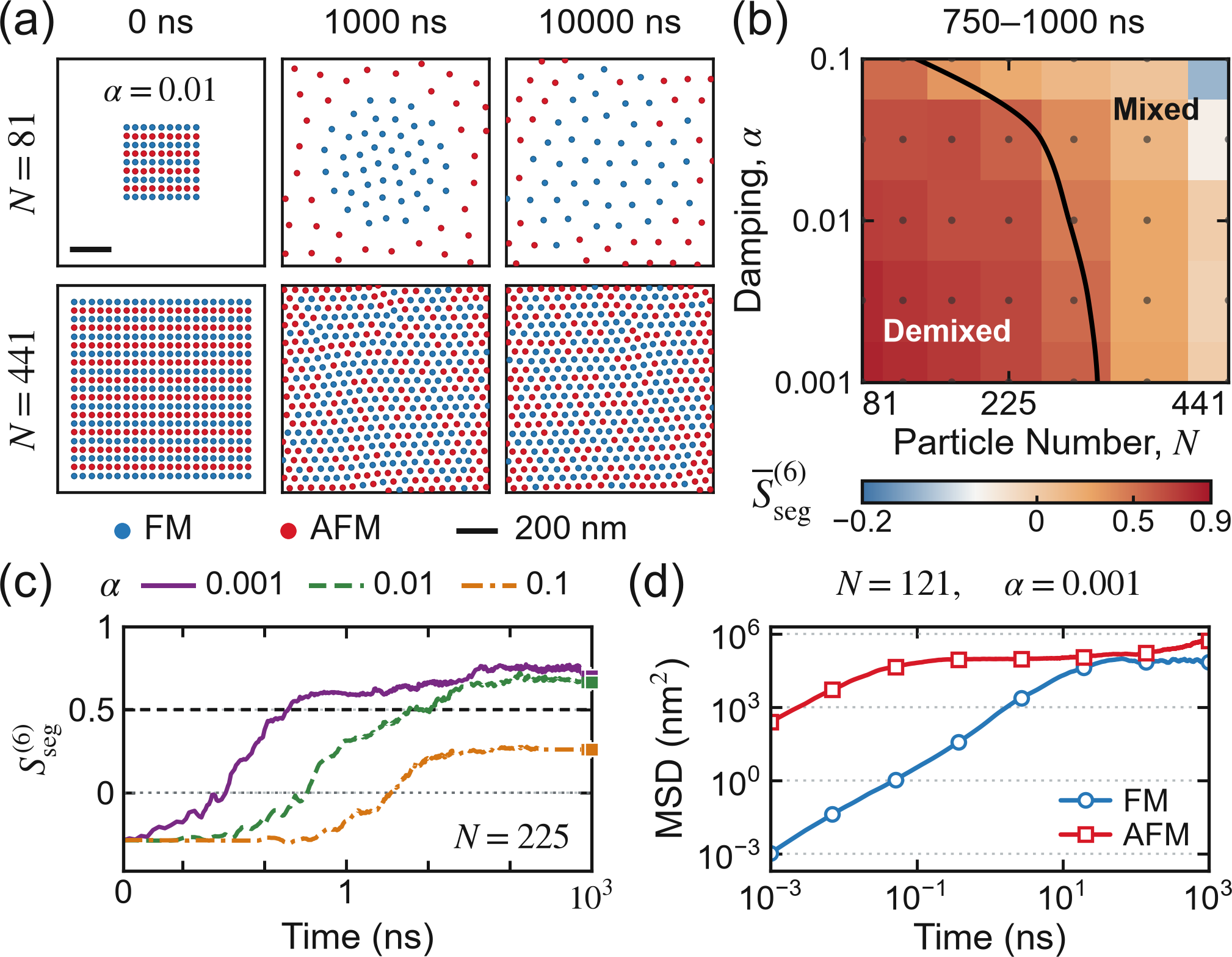}}
\caption{%
Particle-based model demonstrating the demixing and caging in a binary mixture of FM and AFM skyrmions.
(a) Snapshots of the striped skyrmion patches at different times, where $\alpha=0.01$; $N=81$ or $441$. The FM and AFM species are blue and red. These typical states illustrate initially mixed, spontaneously demixed, and possible remixed configurations, respectively. Scale bar, $200$ nm.
(b) Mean $S_{\text{seg}}^{(6)}$ over $t=750$-$1000$ ns. Gray dots mark the simulated points. Black curve denotes the $S_{\text{seg}}^{(6)}=0.5$ reference contour.
(c) Sorting at $N=225$. Black dashed line marks the same reference level, dotted line the random-label expectation, and thick segments the late-time means.
(d) Species-resolved MSD at $\alpha=0.001$ and $N=121$ on logarithmic axes. The MSD vanishes at release.
}
\label{FIG3}
\end{figure}

\begin{figure}[t]
\centerline{\includegraphics[width=0.475\textwidth]{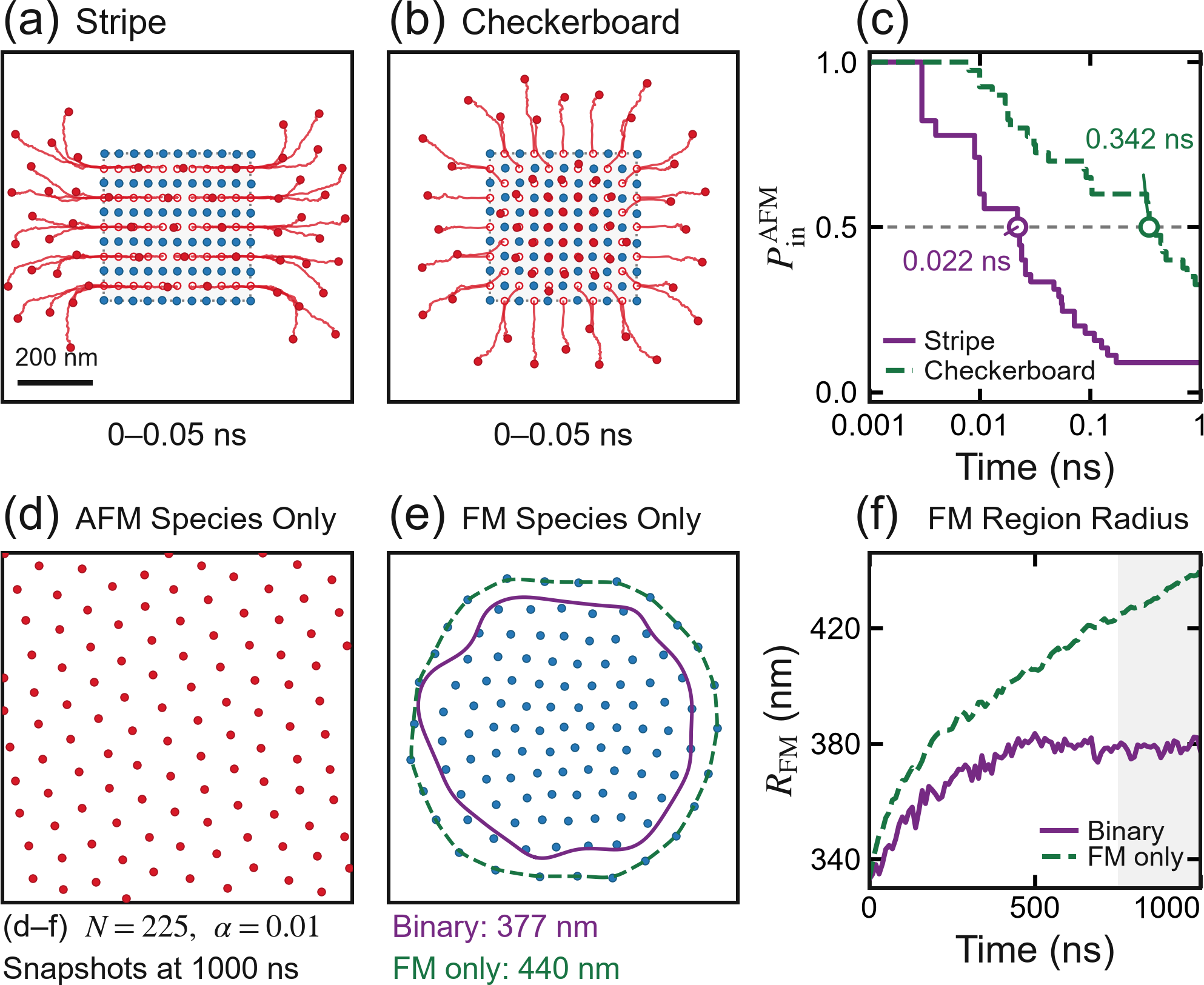}}
\caption{%
Fast escape of AFM skyrmions and slow expansion of FM skyrmions.
(a) Trajectories of AFM skyrmions at $t=0$-$0.05$ ns in the systems with an initial stripe and (b) checkerboard configurations ($\alpha=0.001$, $N=121$).
Open red circles mark initial sites, filled symbols mark endpoints.
(c) Survival of initially interior AFM skyrmions in the stripe (a) and checkerboard (b) runs, sampled every $0.001$ ns. Horizontal dashed line marks $P_{\text{in}}^{\text{AFM}}=0.5$; circles mark the first sampled half-escape times.
(d) AFM-species-only and (e) FM-species-only systems with the same initial checkerboard configuration ($\alpha=0.01$, $N=225$).
In (e), binary (purple) and FM-species-only (green) outlines overlay the FM-species-only snapshot at $1000$ ns.
(f) Area-equivalent FM region radii for both preparations in (e). Shading marks $t=750$-$1000$ ns.
}
\label{FIG4}
\end{figure}


Phase separation is a ubiquitous collective phenomenon in soft and living matter, in which an initially mixed system spontaneously separates into compositionally distinct phases~\cite{Schroter_PRE2006,Cates_MIPS2015,Stenhammar_PRL2015,Grosberg_PRE2015,Ilker_PRR2020,Li_SM2022,Weber_PRL2016,McCarthy_PRL2024}.
The constituent ``particles'' may be colloids, macromolecules, or biological cells, whose demixing can be governed by differences in their interactions, size, shape, mobility, or self-propulsion~\cite{Cates_MIPS2015}. Beyond its fundamental importance, phase separation underlies numerous applications, including particle and cell sorting, chemical separation, membrane organization, colloidal self-assembly, and the fabrication of energy materials~\cite{Iqbal_BPO2016,Shen_Nano2024}.
These examples primarily involve mesoscopic constituents, raising a natural question: Can analogous demixing phenomena emerge in systems composed of much smaller, more fundamental particles?

Magnetic skyrmions~\cite{Bogdanov_JMMM1994,Bogdanov_JMMM1999,Roszler_N2006,Muhlbauer_S2009,Yu_N2010,Jiang_S2015,Gao_N2020,Jani_N2021,Pham_S2024} provide a promising platform for exploring the above question.
They are nanoscale particle-like spin textures~\cite{Reichhardt_RMP2022,Lin_PRB2013} carrying an integer topological charge $Q=\frac{1}{4\pi}\int\boldsymbol{m}\cdot(\frac{\partial\boldsymbol{m}}{\partial x}\times\frac{\partial\boldsymbol{m}}{\partial y})\mathrm{d}x\mathrm{d}y$, where $\boldsymbol{m}$ denotes the normalized magnetization~\cite{Nagaosa_NNANO2013,Fert_NATREVMAT2017,Zhang_JPCM2020,Ohki_JPCM2025,Rosch_SA2026}.
Magnetic skyrmions can exhibit intriguing odd dynamics~\cite{Zang_PRL2011,Jiang_NPHYS2017,Litzius_NPHYS2017,Zhang_PRB2023A,Raab_PRE2024,Zhang_PNAS2025,Reichhardt_PRR2026} and collective behavior reminiscent of soft and active matter~\cite{Zhang_P2025,Zhang_NL2023,Silva_PRL2025,Zhang_NPJS2026,Bechinger_RMP2016,Vrugt_RMP2026,RZ_NRM2021,RZ_NM2021,Coelho_NP2026,Tang_1,Tang_2}.
These properties also make them promising candidates for information processing and intelligent computing~\cite{Li_MH2021,Tomasello_SREP2014,Zhang_SREP2015A,Li_SB2022,Chen_N2024,Pinna_PRA2018,Jakobs_NN2019,Ding_SA2025,Zhang_PNAS2025}.

In magnets, there are different species of skyrmions, such as ferromagnetic (FM)~\cite{Muhlbauer_S2009,Yu_N2010,Jiang_S2015,Jiang_NPHYS2017,Litzius_NPHYS2017} and antiferromagnetic (AFM) skyrmions~\cite{Gao_N2020,Jani_N2021,Pham_S2024,Zhang_SREP2016A,Tretiakov_PRL2016,Zhang_NC2016,Dohi_NC2019,Legrand_NM2020,Mandru_NC2020,Juge_NC2022,Darwin_AS2026,Fallon_NM2026,Bhukta_NP2026,Anne_PRB2026,Han_NEWTON2025}.
%
%
Although current-induced laning has been studied in an FM skyrmion--skyrmionium mixture~\cite{Vizarim_PRB2025}, the collective thermal motion of distinct, interacting skyrmion species remains largely unexplored.
At finite temperatures, skyrmions undergo particle-like Brownian motion~\cite{Schutte_PRB2014,Tretiakov_PRL2016,Miltat_PRB2018,Nozaki_APL2019,Weissenhofer_NJP2020,Zhao_PRL2020,Miki_JPSJ2021,Zhou_PRB2021,Jing_PRB2021,Song_AFM2021,Weissenhofer_PRL2021,Zhang_NL2023,Dohi_NC2023,Gruber_AM2023,Rieger_PRB2023,Brems_PRL2025,Zhang_NPJS2026,Jakobs_NN2019,Zhu_PRA2020,Raab_NC2022,Beneke_NC2024}.
Intriguingly, FM skyrmions exhibit $Q$-dependent gyrotropic responses~\cite{Zhao_PRL2020}, whereas AFM skyrmions have vanishing net gyrotropic responses~\cite{Tretiakov_PRL2016}.
Consequently, the two skyrmion species can exhibit markedly different diffusivities even at the same temperature~\cite{Miltat_PRB2018,Weissenhofer_NJP2020,Jing_PRB2021,Dohi_NC2023}, raising the intriguing question of what collective behavior may emerge when they are mixed.

Here, we consider a binary mixture of FM bilayer skyrmions ($Q=1$) and AFM bilayer skyrmions ($Q=0$) in a magnetic trilayer with opposite signs of interlayer exchange coupling at its two interfaces [Fig.~\ref{FIG1}(a)].
The AFM bilayer skyrmions are known as synthetic AFM skyrmions~\cite{Zhang_NC2016,Dohi_NC2019,Legrand_NM2020,Mandru_NC2020,Juge_NC2022,Darwin_AS2026,Fallon_NM2026,Bhukta_NP2026,Anne_PRB2026}.
The two species have comparable sizes and shapes but distinct diffusivities and gyrotropic responses, while interacting through short-ranged repulsive forces~\cite{Reichhardt_RMP2022,Lin_PRB2013}.
We investigate the emergence of demixing in such a binary mixture, establishing a connection between the collective skyrmion dynamics and the nonequilibrium phase separation physics, with potential implications for spintronic functionalities~\cite{Jakobs_NN2019,Zhu_PRA2020,Raab_NC2022,Beneke_NC2024}.


For an FM bilayer skyrmion, its Brownian dynamics can be described by the equation of motion~\cite{Thiele_PRL1973,Zhang_NPJS2026,Tomasello_SREP2014,Dohi_NC2023}
$\boldsymbol{G}\times\boldsymbol{v}+\alpha\D\boldsymbol{v}=\boldsymbol{F}_{\text{th}}(t)$,
where $\boldsymbol{G}=8\pi Q\hat{\boldsymbol{z}}$ is the gyromagnetic coupling vector, and $\boldsymbol{v}$ is the velocity.
A nonzero $Q$ will result in a Magnus force acting on the skyrmion $\boldsymbol{F}_{\text{M}}=\boldsymbol{G}\times\boldsymbol{v}$, which may result in odd dynamics when $v\neq 0$ [Fig.~\ref{FIG1} (b)], such as the skyrmion Hall effect~\cite{Jiang_NPHYS2017,Litzius_NPHYS2017} and pair rotation~\cite{Zhang_NPJS2026}.
$\alpha$ is the damping parameter and $\D$ is the dissipative coefficient.
$\boldsymbol{F}_{\text{th}}(t)$ is a Gaussian stochastic force describing the thermal effect (\blue{Appendix A}), which has a zero mean $\left\langle F_{\text{th},i}(t)\right\rangle=0$ and white-noise correlations $\left\langle F_{\text{th},i}(t)F_{\text{th},j}(t')\right\rangle=2k_{\text{B}}T\alpha\D\delta_{ij}\delta(t-t')$.
Hence, the two-dimensional (2D) mean square displacement (MSD) of the FM skyrmion is
$\left\langle\Delta x^{2}\right\rangle+\left\langle\Delta y^{2}\right\rangle=4D_{\text{FM}}t$,
and the diffusion constant [Fig.~\ref{FIG1}(c)] is given as
$D_{\text{FM}}=k_{\text{B}}T\alpha\D/[G^2+(\alpha\D)^2]$.

For an AFM bilayer skyrmion with $Q=0$, its Brownian dynamics is described by
$\alpha\D\boldsymbol{v}=\boldsymbol{F}_{\text{th}}(t)$,
where the term $\boldsymbol{F}_{\text{M}}$ vanishes~\cite{Zhang_SREP2016A,Tretiakov_PRL2016,Zhang_NC2016}.
Therefore, AFM skyrmions behave like conventional rigid particles [Fig.~\ref{FIG1}(b)].
%
%
%
Their diffusion constant [Fig.~\ref{FIG1}(c)] is thus given as
$D_{\text{AFM}}=k_{\text{B}}T/\alpha\D$.

For a binary mixture of FM and AFM skyrmions, we consider the ratio between their diffusion constants
\begin{equation}
D:=\frac{D_{\text{FM}}}{D_{\text{AFM}}}=1/[1+(G/\alpha\D)^2].
\label{eq:Diffusion_Ratio}
\end{equation}
%
%
Since each skyrmion species is made of two layers (Fig.~\ref{FIG1}), and the two species have basically equal size, one can assume that $Q=1$, $G_{\text{FM}}=8\pi|Q|$, and $\D_{\text{AFM}}=\D_{\text{FM}}\approx G_{\text{FM}}$ (\blue{Appendix B}).
As a result, $D$ in Eq.~(\ref{eq:Diffusion_Ratio}) can be controlled by adjusting $\alpha$ as $D\sim 1/[1+(1/\alpha)^2]$.

To explore Brownian behavior, we assume $\alpha\ll 1$, and consequently we find [Fig.~\ref{FIG1}(d)]
\begin{equation}
D\sim\alpha^2.
\label{eq:Diffusion_Ratio_Alpha}
\end{equation}
%
%
Namely, $D_{\text{FM}}\ll D_{\text{AFM}}$ as $\alpha^2\ll 1$.
For $\alpha=0.01$-$0.03$, $D\sim 10^{-4}$-$10^{-3}$; these values fall within the range suggested by Weber et al.~\cite{Weber_PRL2016}, where the demixing can happen.


To examine the demixing behavior in a binary mixture of FM and AFM skyrmion species, we first carry out spin dynamics simulations~\cite{MuMax} at $\alpha=0.01$ ($D\sim 10^{-4}$) and a fixed temperature $T=10$ K (\blue{Appendix A}).
We first place a relaxed bilayer skyrmion in the trilayer, and we find both FM and AFM species can demonstrate free Brownian motion and remain thermally stable during the observation time window.
Based on the ensemble-averaged MSD (\blue{Fig.~S1}~\cite{SM}), we find the FM species has a diffusion constant [Fig.~\ref{FIG1}(c)]
$\bar{D}_{\text{FM}}=0.022 \pm 0.0001$ nm$^{2}$ ns$^{-1}$,
%
%
where the overbar indicates that the value is obtained from the MSD averaged over ten independent simulation runs. The uncertainties are standard errors.
At the same condition, the AFM species has a significantly larger diffusion constant
$\bar{D}_{\text{AFM}}=134.5 \pm 0.27$ nm$^{2}$ ns$^{-1}$.
%
%
Namely,
$D=\bar{D}_{\text{FM}}/\bar{D}_{\text{AFM}}=1.6\times 10^{-4}$,
which is in line with the theoretical estimate [Fig.~\ref{FIG1}(d)].
We also simulate the dynamics at different $\alpha$ and find the $\alpha$-$D$ relations for both FM and AFM species [Fig.~\ref{FIG1}(c)], which agree well with theoretical solutions:
$D_{\text{FM}}=k_{\text{B}}T\alpha\D_{\text{FM}}/[G^{2}_{\text{FM}}+(\alpha\D_{\text{FM}})^2]$
and
$D_{\text{AFM}}=k_{\text{B}}T/\alpha\D_{\text{AFM}}$.
Therefore, the dissipative coefficients for the two species can be obtained based on measured diffusion constants; for example, at $\alpha=0.01$,
$\D_{\text{FM}}=33.6$
%
%
and
$\D_{\text{AFM}}=31.2$.
%
%
The two species have nearly identical dissipative coefficients, and the slight difference is due to their slightly different sizes (\blue{Appendix B}).

In Fig.~\ref{FIG2}, we further simulate the spin dynamics of a $1000\times 1000$ nm$^{2}$ trilayer containing both FM and AFM bilayer skyrmions at $\alpha=0.01$ and $T=10$ K.
An artificially constructed binary mixture of FM and AFM skyrmions is initially relaxed at the sample center.
We consider a square array of $9 \times 9$ skyrmions, including five horizontal lines of FM species and four horizontal lines of AFM species. Each row of AFM species is sandwiched between two rows of FM species; it is a mixed configuration along the vertical direction.
The total number of skyrmions thus equals $N=81$.
The FM skyrmions are stabilized in the top and middle layers, whereas the AFM skyrmions are stabilized in the middle and bottom layers. Inter-species interactions occur in the middle layer, where both species coexist [Fig.~\ref{FIG1}(a)].

In Figs.~\ref{FIG2}(a) and~\ref{FIG2}(b), we show the time-dependent positions of both FM and AFM species, in the horizontal ($x$) and vertical ($y$) dimensions, respectively.
At $t=0$-$100$ ns, some AFM skyrmions rapidly diffuse along the $\pm x$ directions owing to their significantly higher diffusivity and strong repulsive interactions with the slowly diffusing FM skyrmions. These inter-species interactions confine the AFM skyrmions to quasi-one-dimensional horizontal channels, resulting in pronounced outward translational diffusion.
After $t=100$ ns, spontaneous demixing emerges along both the horizontal and vertical directions, with most of the more diffusive AFM skyrmions moving away from the FM species, whereas the FM skyrmions remain near the sample center and exhibit both collective rotation and local pair rotation (\blue{Video~1}~\cite{SM}).

At $t=1000$-$3000$ ns, the FM skyrmions remain surrounded by the AFM species, resulting in a demixed spatial distribution in the $x$-$y$ plane [Fig.~\ref{FIG2}(c); \blue{Figs.~S2 and~S3}~\cite{SM}].
During this relatively long period, the FM skyrmions slowly diffuse away from one another but remain relatively close, making it difficult for the AFM skyrmions to remix with the FM species due to the inter-species repulsions.
In such a case, the AFM species may also act as a cage, limiting the outward diffusion of FM skyrmions.
Note that remixing is expected to become possible at sufficiently low overall skyrmion densities, where the system exhibits gas-like behavior with weak inter-skyrmion interactions. Conversely, both demixing and mixing may be suppressed at extremely high skyrmion densities, where the system behaves like a jammed state (\blue{Figs.~S4 and~S5; Videos~2 and~3}~\cite{SM}).

For $t=0$-$3000$ ns, the total numbers of FM and AFM skyrmions are always equal to $45$ and $36$, respectively [Fig.~\ref{FIG2}(d)]. The middle layer shows $|Q|=N=81$ as both species coexist. No skyrmion is annihilated during the demixing process.
In Fig.~\ref{FIG2}(e), top-view snapshots of the top, middle, and bottom layers at selected times clearly illustrate the demixing process.
We also highlight the cross-sectional view of the FM and AFM skyrmions in Fig.~\ref{FIG2}(f).

The demixing and caging effects should depend on $D$ as well as the overall skyrmion density, similar to those observed in binary particle systems~\cite{Weber_PRL2016}.
Furthermore, demixing may happen for different initial configurations (\blue{Fig.~S6; Video 4}~\cite{SM}).
We therefore investigate these effects using a particle-based model that enables more efficient simulations of the FM and AFM bilayer skyrmions (\blue{Appendix C}).

In Fig.~\ref{FIG3}, we show how demixing depends on $D$ and the overall skyrmion density for the striped initial configuration (\blue{Videos~5-7}~\cite{SM}).
At $\alpha=0.01$, the $N=81$ striped patch develops a fully demixed configuration by $1000$ ns, with an FM-rich core surrounded by AFM skyrmions, whereas the $N=441$ system remains mixed over the same interval [Fig.~\ref{FIG3}(a)]. This comparison illustrates the density dependence at fixed $D(\alpha)$.
At $t=10000$ ns, the $N=81$ striped patch undergoes a remixing process in which AFM skyrmions diffuse back into the FM-rich core as the spacing between FM skyrmions increases.
At lower damping ($\alpha=0.001$) and $N=121$, the early AFM MSD greatly exceeds that of the FM skyrmions [Fig.~\ref{FIG3}(d)]. By about $50$ ns, the FM MSD reaches a plateau that persists to $1000$ ns, while the AFM MSD continues to grow. Over this interval the FM-rich core persists, with AFM skyrmions occupying the surrounding area.
We measure the degree of local sorting in a finite observation window [Fig.~\ref{FIG3}(b)].
The six-neighbor segregation index $S_{\text{seg}}^{(6)}$ compares the fraction of unlike neighbors with the expected fraction for randomly assigned species labels at the same composition. Larger positive values indicate stronger enrichment of like-species neighbors, values close to zero indicate nearly random mixing at the local level, and negative values indicate an excess of unlike neighbors.
The black line at $\overline{S}_{\text{seg}}^{(6)}=0.5$ is a convenient reference contour; the fraction of unlike neighbors is half its random-label value.
As $\alpha$ decreases, a comparable degree of segregation extends to higher particle numbers $N$.
Fig.~\ref{FIG3}(c) shows how this sorting develops from the same striped preparation at $N=225$. The initial negative index reflects the alternating species rows. At $\alpha=0.001$ and $0.01$, the index crosses $0.5$ and remains above it throughout the late-time window. At $\alpha=0.1$ the late mean is $0.26$, corresponding to about $26\%$ fewer unlike neighbors than for random labels. The tendency toward demixing is thus weak compared with the two lower-damping runs.

In the striped configuration, AFM skyrmions move along the channels between FM rows. In the checkerboard configuration, they spread along both lattice axes [Figs.~\ref{FIG4}(a) and~\ref{FIG4}(b)].
We quantify escape by $P_{\text{in}}^{\text{AFM}}(t)$, the fraction of AFM skyrmions initially inside the patch that have never crossed its original boundary by $t$ [Fig.~\ref{FIG4}(c)].
It shows the stripe channels can accelerate demixing by allowing AFM skyrmions to separate easily from the FM species.

We also split the $N=225$ checkerboard configuration into AFM-only and FM-only preparations and follow each species from the same sites it occupied in the binary mixture [Figs.~\ref{FIG4}(d) and~\ref{FIG4}(e)].
We measure the size of the FM skyrmion region by $R_{\text{FM}}=\sqrt{|\Omega_{\text{FM}}|/\pi}$, where $|\Omega_{\text{FM}}|$ is the area enclosed by its fitted outline.
At $\alpha=0.01$, $R_{\text{FM}}$ levels off near $380$ nm in the mixture while the FM-only region continues to expand, reaching $440$ nm at $t=1000$ ns [Fig.~\ref{FIG4}(f)].
Therefore, the presence of AFM species could limit the expansion of the FM species over the simulated time window.

It is noteworthy that when inter-species interactions are switched off (\blue{Fig.~S7}~\cite{SM}), AFM skyrmions spread throughout the sample without fully separating from the FM species, suggesting that inter-species repulsion is essential for pronounced demixing. Removing the gyrotropic response of the FM species while maintaining the diffusivity contrast (\blue{Fig.~S8}~\cite{SM}) reveals that gyrotropic dynamics not only induces collective and pair rotations but also enhances FM skyrmion motion. It can facilitate demixing in the checkerboard configuration by promoting channel formation, whereas it may hinder demixing in the striped configuration by disrupting existing parallel channels.


In conclusion, we have proposed a trilayer structure hosting interacting FM and AFM bilayer skyrmions, whose distinct topologies give rise to different diffusivities and can lead to long-lived nonequilibrium demixing from artificially prepared initial configurations.
The observed demixing should be distinguished from thermodynamic phase separation. Since both species experience the same temperature and identical pairwise repulsive interactions, their equilibrium distribution is not expected to favor segregation. Instead, the observed nonequilibrium demixing arises from the large diffusivity contrast between the two species and their initial spatial arrangement.
The gyrotropic response of FM skyrmions further modifies their relaxation dynamics, inducing rotational motion and influencing segregation dynamics in an initial-configuration-dependent manner.
Inter-species repulsion could suppress remixing once segregation has developed.
Studies of odd dynamics have largely focused on single-component systems~\cite{Banerjee_NC2017,Kalz_PRL2022,Scheibner_NP2020,Fruchart_ARCMP2023}. Not much is known about mixtures. Our findings may have broader implications for systems exhibiting odd dynamics or odd viscosity, including mixtures of spinning colloids or circular swimmers with different degrees of chirality, as well as particle mixtures in fluids or solids undergoing shear-induced diffusion or disordering. Our work thus opens avenues for exploring nonequilibrium collective dynamics in multi-component systems with species-dependent dynamics.

\begin{acknowledgments}
X.Z. acknowledges the support from the HKUST IAS Center for Quantum Matter, and the support by the Grants-in-Aid for Scientific Research from JSPS KAKENHI (JP25K17939, JP20F20363).
C.R. and C.J.O.R. acknowledge the support by the U.S. Department of Energy through the Los Alamos National Laboratory. Los Alamos National Laboratory is operated by Triad National Security, LLC, for the National Nuclear Security Administration of the U.S. Department of Energy (Contract~No.~892333218NCA000001).
M.M. acknowledges the support by the CREST, the Japan Science and Technology Agency (JPMJCR20T1), and the support by the Grants-in-Aid for Scientific Research from JSPS KAKENHI (JP25H00611, JP24H02231, JP23H04522, JP20H00337), and the Waseda University Grant for Special Research Projects (2026C-147).
Q.S. acknowledges the support from RGC GRF (16309924), NSFC/RGC JRS (N\_HKUST675/24), and MOST Key R\&D Program (MOST22SC01).
R.Z. acknowledges the support by the State Key Laboratory of Displays and Opto-Electronics (ITC-PSKL12EG02), and the support from Research Grants Council of Hong Kong via Grant No. 16308225, and No. C6041-24G-C.
\end{acknowledgments}



\clearpage


\section{End Matter}

\textit{Appendix A: Spin dynamics simulation methods}---In this work, we performed computational experiments by simulating the spin dynamics of the entire system using the MuMax simulator~\cite{MuMax}.
We consider spin dynamics at finite temperature governed by the stochastic Landau-Lifshitz-Gilbert equation $\partial_{t}\boldsymbol{m}=-\gamma_{0}\boldsymbol{m}\times(\boldsymbol{h}_{\text{eff}}+\boldsymbol{h}_{\text{f}})+\alpha(\boldsymbol{m}\times\partial_{t}\boldsymbol{m})$,
where $\boldsymbol{m}$ is the reduced magnetization,
$\gamma_{0}=2.211\times 10^{5}$ m A$^{-1}$ s$^{-1}$ is the absolute gyromagnetic ratio,
$\alpha=0.001$-$0.1$ is the Gilbert damping parameter,
$\boldsymbol{h}_{\rm{eff}}=-\frac{1}{\mu_{0}M_{\text{S}}}\cdot\frac{\delta\varepsilon}{\delta\boldsymbol{m}}$ is the effective field.
$\mu_{0}$ and $\varepsilon$ denote the vacuum permeability constant and average energy density, respectively.
$M_{\text{S}}=580$ kA m$^{-1}$ is the saturation magnetization.
$\boldsymbol{h}_{\text{f}}$ is a thermal fluctuating field satisfying
$<h_{i}(\boldsymbol{x},t)>=0$ and
$<h_{i}(\boldsymbol{x},t)h_{j}(\boldsymbol{x}',t')>=\frac{2\alpha k_{\text{B}}T}{M_\text{S}\gamma_0\mu_0 V}\delta_{ij}\delta(\boldsymbol{x}-\boldsymbol{x}')\delta(t-t')$,
where $i$ and $j$ are Cartesian components, $k_{\text{B}}$ is the Boltzmann constant, $T$ is the temperature, and $V$ is the volume of a single mesh cell.
$\delta_{ij}$ and $\delta(\dots)$ denote the Kronecker and Dirac delta symbols, respectively.
The energy terms for each magnetic layer include the ferromagnetic exchange, interface-induced Dzyaloshinskii-Moriya (DM) interaction, perpendicular magnetic anisotropy (PMA), and demagnetization. Hence, the average energy density of each magnetic layer is expressed as
$\varepsilon_{n}=A\left(\nabla\boldsymbol{m}_{n}\right)^{2}+D_{\text{DM}}\left[m_{n, z}\left(\boldsymbol{m}_{n}\cdot\nabla\right)-\left(\nabla\cdot\boldsymbol{m}_{n}\right)m_{n, z}\right]-K(\boldsymbol{n}\cdot\boldsymbol{m}_{n})^2-\frac{M_{\text{S}}}{2}(\boldsymbol{m}_{n}\cdot\boldsymbol{B}_{\text{d}})-M_{\text{S}}(\boldsymbol{m}_{n}\cdot\boldsymbol{B}_{\text{a}})$
with $\boldsymbol{B}_{\text{d}}$ being the demagnetization field and $\boldsymbol{B}_{\text{a}}$ being the applied external magnetic field. $n$ is the magnetic layer index ($n=1,2,3$). For the bottom layer, $n=1$. For the middle layer, $n=2$. For the top layer, $n=3$. $\boldsymbol{n}$ is the unit surface normal vector. $m_{n, z}$ is the out-of-plane component of $\boldsymbol{m}_{n}$.
For the trilayer structure, the interlayer coupling energy density is
$\varepsilon_{\text{Inter}}=-A_{\text{MB}}\boldsymbol{m}_{1}\cdot\boldsymbol{m}_{2}-A_{\text{TM}}\boldsymbol{m}_{2}\cdot\boldsymbol{m}_{3}$.
Hence, the total average energy density $\varepsilon=\sum_{n=1}^{3}\varepsilon_{n}+\varepsilon_{\text{Inter}}$.
We note that the default sample size is $1000$ nm both in the length $x$ and width $y$ dimensions. The thickness of each magnetic layer equals $1$ nm. The intralayer exchange constant $A=15$ pJ m$^{-1}$. The top and middle layers are ferromagnetically exchange-coupled and their interlayer exchange coupling $A_{\text{TM}}=A/1000$. The middle and bottom layers are antiferromagnetically exchange-coupled and their interlayer exchange coupling $A_{\text{MB}}=-A/1000$. For all layers, the DM interaction constant $D_{\text{DM}}=3$ mJ m$^{-2}$ and the PMA constant $K=0.8$ MJ m$^{-3}$.
In binary system simulations, the $2$-spin-wide sample edge has an enhanced PMA ($K_{\text{e}}=10K$) in order to prevent skyrmions from being destroyed at the edge. Periodic boundary conditions are also used in some simulations when necessary, such as the MSD simulations.
In all spin dynamics simulations, the mesh size is set to $2.5$ $\times$ $2.5$ $\times$ $1$ nm$^3$ and a fixed finite-temperature integration time step of $10$ fs is applied.
For the spin relaxation simulations, we use the default energy minimization criteria in MuMax.

\vbox{}
\textit{Appendix B: Dissipative coefficient calculation}---The dissipative coefficients $\D_{\text{FM}}$ and $\D_{\text{AFM}}$ can be directly calculated based on the spin configurations of FM and AFM skyrmions, respectively.
It is the nonzero diagonal component of the dissipative tensor in the Thiele equation of motion~\cite{Thiele_PRL1973,Zhang_NPJS2026,Tomasello_SREP2014,Dohi_NC2023},
\begin{equation}
\boldsymbol{\D}=\begin{pmatrix} \D_{xx} & \D_{xy} \\ \D_{yx} & \D_{yy} \end{pmatrix},
\label{eq:Dissipative_Tensor}
\end{equation}
which describes the dissipative force acting on a moving skyrmion.
The tensor components can be calculated based on
\begin{equation}
\D_{\mu\nu}=\int\frac{\partial\boldsymbol{m}}{\partial\mu}\cdot\frac{\partial\boldsymbol{m}}{\partial\nu}\mathrm{d}x\mathrm{d}y,
\label{eq:Dxx-Dyy-Dxy-Dyx}
\end{equation}
where $\mu$ and $\nu$ run over $x$ and $y$. The integrations are carried out over the single-layer region containing an isolated skyrmion.
For a compact and axisymmetric single-layer skyrmion, one will have $\D_{xx}=\D_{yy}=\D$ and $\D_{xy}=\D_{yx}=0$.
For both the FM and AFM bilayer skyrmions in our trilayer model (\blue{Fig.~S1 in SM}~\cite{SM}), the dissipative coefficient is additive because that the dissipation does not depend on $Q$ and $\D_{\mu\nu}(-\boldsymbol{m})=\D_{\mu\nu}(\boldsymbol{m})$.
Therefore, by calculating $\D_{\mu\nu}$ of each layer of the FM and AFM bilayer skyrmions at $T=0$ K, we find that
$\D_{\text{FM}}=2\D_{xx}^{\text{FM}}=2\D_{yy}^{\text{FM}}=28.2$, and
$\D_{\text{AFM}}=2\D_{xx}^{\text{AFM}}=2\D_{yy}^{\text{AFM}}=26.8$.
Indeed, for both the FM and AFM bilayer skyrmions, we find that
$\D_{xy}=\D_{yx}\sim 0$.
Consequently, the dissipative coefficient of either the FM or AFM bilayer skyrmion at $T=0$ K is very close to $8\pi$, justifying our assumption that $\D_{\text{AFM}}\sim\D_{\text{FM}}\sim G_{\text{FM}}=8\pi|Q|$ with $|Q|=1$.
There are two points that should be noted.
Firstly, for both species, the average skyrmion size is expected to increase weakly with temperature at low temperatures and more rapidly at higher temperatures~\cite{Tomasello_PRB2018}, which means that the skyrmions could have larger dissipative coefficients at higher temperatures.
In our spin dynamics simulations, we focus on a fixed low temperature of $T=10$ K, where both the FM and AFM bilayer skyrmions can remain small, stable, and effectively diffusive.
The values of $\D_{\text{FM}}$ and $\D_{\text{AFM}}$ obtained at $T=10$ K from the $D$-$\D$ relations are, as expected, moderately larger than the corresponding values calculated at $T=0$ K.
Secondly, it can be seen that $\D_{\text{AFM}}$ is slightly smaller than $\D_{\text{FM}}$ at $T=0$ K. This difference arises because the relaxed AFM bilayer skyrmion is slightly smaller than the FM bilayer skyrmion. The reason is that the magnetic dipole-dipole interaction tends to increase the skyrmion size in ferromagnetically coupled layers, while it tends to reduce the skyrmion size in antiferromagnetically coupled layers.
We also note that simulating the dynamics at higher temperatures is possible in principle, however, the stability and lifetime of skyrmions generally decrease with increasing temperature. Hence, a low temperature is favorable for investigating skyrmion diffusion, provided that the observation time window is sufficiently long.

\vbox{}
\textit{Appendix C: Particle-model dynamics}---We describe each bilayer skyrmion by its in-plane center $\boldsymbol r_i$ and velocity $\boldsymbol v_i$. Including pair forces, the stochastic Thiele equation reads
\begin{equation}
 C\bigl(\boldsymbol G_i\times\boldsymbol v_i+\alpha\D\boldsymbol v_i\bigr)
 =\sum_{j\ne i}\boldsymbol F_{ij}+\boldsymbol F_{{\rm th},i}(t).
 \label{eq:Particle_Model}
\end{equation}
Here $C=\mu_0 M_{\text{S}}a/|\gamma_0|$ is a dimensional scale factor~\cite{Tomasello_SREP2014,Dohi_NC2023}, where $a=1$ nm is the single layer thickness.
The gyrovector is $\boldsymbol G_i=8\pi Q_i\hat{\boldsymbol z}$, with $Q_i=1$ for FM and $Q_i=0$ for AFM skyrmions. For simplicity, we use $\D=32$ for both species. The thermal forces are independent Gaussian white noises with zero mean and covariance $2k_{\rm B}T C\alpha\D\,\delta(t-t')$ for each Cartesian component of each particle. We integrate the equation by the Euler-Maruyama method with a time step of $10^{-5}$ ns. Varying $\alpha$ changes the free diffusivity ratio $D=D_{\rm FM}/D_{\rm AFM}$ as in Eq.~(\ref{eq:Diffusion_Ratio}).

In the particle model, all pairs interact through the same repulsive force, and only the FM skyrmions experience a Magnus force. The magnitude of repulsion is $F_0K_1(r/\lambda)$ for separations $3\leq r<180$ nm, with $F_0=5.52$ pN, $\lambda=30$ nm, and $K_1$ the modified Bessel function of the second kind. The force decreases linearly to zero below 3 nm and vanishes beyond the cutoff. We release a square patch of lattice spacing 42 nm in a periodic square of side $L=1~\mu{\rm m}$ at $T=10$ K. Pair forces use minimum-image separations. At fixed spacing and box area, we vary the overall density by changing the number of particles $N$. Species labels alternate between rows in the striped patch and along both axes in the checkerboard.


For Fig.~\ref{FIG3}, we identify the six nearest neighbors of each particle using periodic distances. If $p_{\rm u}$ is the fraction of these neighbors of unlike species, averaged over all particles, the sorting index is $S_{\rm seg}^{(6)}=1-p_{\rm u}/p_0$, with $p_0=2N_{\rm FM}N_{\rm AFM}/[N(N-1)]$ for randomly assigned labels at fixed species counts. We average the index over 750--1000 ns for each $(N,\alpha)$ in one realization. To locate the contour at 0.5, we interpolate linearly in $N$ at each sampled damping and connect the crossings by shape-preserving interpolation in $\log_{10}\alpha$. The species-resolved MSD is the mean squared displacement from the initial positions, calculated from unwrapped trajectories.

For Fig.~\ref{FIG4}(c), we follow the AFM skyrmions that start strictly inside the square bounded by the outermost rows and columns of the initial patch. We define $P_{\rm in}^{\rm AFM}(t)$ as the fraction of this initial population whose unwrapped centers remain inside or on the boundary at every sampled time through $t$. The half-escape time is the first sampled time at which $P_{\rm in}^{\rm AFM}(t)\leq 0.5$.


For the single-species controls in Figs.~\ref{FIG4}(d)-\ref{FIG4}(f), we remove either species from the initial checkerboard and evolve the remaining particles from their original sites using the same box, temperature, damping, and pair force as in the mixture. To measure the FM region in each preparation containing FM skyrmions, we triangulate the FM centers and their periodic images, retaining triangles with circumradius at most 75 nm. We smooth the resulting occupancy mask periodically with a Gaussian of width 24 nm (standard deviation) and take its half-height contour as the outline. The enclosed area $|\Omega_{\rm FM}|$ is measured within one periodic cell, so a region spanning a boundary is counted once. We report its area-equivalent radius $R_{\rm FM}=\sqrt{|\Omega_{\rm FM}|/\pi}$ for $R_{\rm FM}<L/2$. The displayed binary outline in Fig.~\ref{FIG4}(e) is smoothed along its perimeter at fixed enclosed area.



\end{document}